\pdfoutput=1
\documentclass[sigconf,nonacm,10pt]{acmart}

\usepackage{pifont}
\usepackage{xurl}
\newcommand{\cmark}{\ding{51}}
\newcommand{\xmark}{\ding{55}}

\title{Elastic Unified-Memory Co-Packing: Bidirectional KV--Sandbox Slab Swapping and Lifecycle-Aware Admission for Local AI Agent Fleets}

\author{Avinash Patnala}
\affiliation{%
  \institution{Independent Researcher}
  \country{USA}
}

\author{Sai Srinivas Somarouthu}
\affiliation{%
  \institution{Independent Researcher}
  \country{USA}
}

\author{Reetu Singh}
\affiliation{%
  \institution{Independent Researcher}
  \country{USA}
}

\begin{document}

\begin{abstract}
Single-node unified-memory workstations such as NVIDIA DGX Spark ($121\text{ GiB}$) eliminate the PCIe transfer wall between CPU and GPU, making it practical to co-locate an open-weights LLM alongside dozens or hundreds of stateful AI agent sandboxes on one host. Yet stock inference engines still carve host DRAM into a rigid, startup-pinned KV cache pool disconnected from co-located sandboxes. In our prior work (\texttt{CoPack-Agents v0.0.1}~\cite{patnala2026copack}), this static boundary caused KV hit rates to collapse from $70.1\%$ to $28.7\%$ at $N=96$ agents even while sandbox RAM sat idle.

We present \texttt{CoPack} (\texttt{v0.0.2}), an elastic memory and admission-control layer for single-node Linux unified-memory hosts ($\text{TP}=1$) requiring no kernel patches or core \texttt{vLLM} forks. \texttt{CoPack} replaces static host-RAM partitioning with four coordinated mechanisms: (1)~an OS \texttt{mmap}/\texttt{munmap} elastic KV slab pool paired with a two-phase shrink-before-grow protocol that shifts physical DRAM bidirectionally between KV cache and zero-swap sandbox cgroups; (2)~proactive reaping of finished agents' KV blocks, lock-free slab compaction, and write-on-evict exclusive disk spilling that bypasses host page cache to eliminate write-through SSD wear; (3)~tier-specialized eviction that protects imminent prefills in the Tier-1 staging buffer while retaining tool-blocked contexts in Tier-2; and (4)~an OpenAI-compatible proxy (\texttt{copackd}) defaulting to unpaced native-priority pass-through, with opt-in fair-queueing and engine-agnostic auto-pacing for non-priority or heavily overcommitted fleets.

We evaluate \texttt{CoPack} on a live NVIDIA DGX Spark (\texttt{GB10}, zero swap) running \texttt{vLLM 0.35.0} across six matched-memory workloads spanning 7B FP8, 32B FP8, and multimodal VLM fleets. Physical memory conservation holds with $0$ violations and $0$ OOM kills across all $16$ elastic traces. In a zero-confounder six-way $60\text{ s}$ real-SLO density sweep (with OS page-cache bypass and a unified end-to-end deadline), \textbf{unpaced Elastic RAM + native \texttt{vLLM} priority} doubles zero-error closed-wave density ($32 \to 64$ agents), cuts \texttt{HIGH} p95 $11.2\times$ at $N=64$ ($24.2 \to 2.16\text{ s}$), is the \emph{only} configuration meeting both $15\text{ s}$ User ($9.61\text{ s}$) and $5\text{ s}$ \texttt{HIGH} ($2.63\text{ s}$) SLOs under overloaded Poisson arrivals ($\lambda=1.0\text{/s}$), and cuts unmasked physical NVMe writes by \textbf{85.1\%--94.7\%}. Across our broader evaluation, \texttt{CoPack} breathes bidirectionally across $3.0 \leftrightarrow 17.0\text{ GiB}$ in $4.2\text{ s}$, cuts logical KV disk reads $83.3\%$--$90.8\%$ on 7B and 32B models, and transparently quantifies its remaining trade-offs: a $+6.5\%$--$11.3\%$ Tier-1$\leftrightarrow$Tier-2 DRAM copy tax and black-box $C_{\text{sat}}$ underestimation under opt-in auto-pacing. Code, tests, and raw datasets are publicly available at \url{https://github.com/abhipatnala/copack-agents}.
\end{abstract}

\maketitle

\section{Introduction}
\label{sec:intro}

Local deployment of multi-agent AI fleets---combining coding workers, GUI automation agents, RAG analysts, stateless monitors, and latency-sensitive alerts---is moving onto high-memory unified-memory workstations such as NVIDIA DGX Spark ($121\text{ GiB}$). On these single-node systems ($\text{TP}=1$), CPU and GPU share one physical DRAM pool, enabling a single operator to run a 7B--32B or multimodal model alongside dozens or hundreds of isolated agent sandboxes.

In our prior work (\texttt{CoPack-Agents v0.0.1}~\cite{patnala2026copack}), we eliminated swap-induced kernel exhaustion via zero-swap dirty-page freezing and introduced phase-aware KV eviction (\texttt{auto\_belady}) plus Virtual Finish Time (VFT) scheduling inside \texttt{vLLM 0.35.0}~\cite{kwon2023vllm}. Yet that study hit an architectural wall: stock \texttt{vLLM} pins a fixed CPU KV buffer (\texttt{cpu\_bytes\_to\_use}) at startup. Once a fleet's live KV working set outgrew that ceiling at $N=96$, KV hit rates collapsed from $70.1\%$ to $28.7\%$ even while gigabytes of host DRAM sat idle in the sandbox cgroup---and conversely, KV-heavy static splits starved concurrent sandbox bursts.

Removing that static boundary on live unified-memory hardware requires solving four coupled systems challenges:
\begin{enumerate}
  \item \textbf{Physical reclamation vs.\ logical accounting:} Standard allocators rarely return freed arenas to Linux. Shifting physical RAM from KV cache to a zero-swap sandbox cgroup without OOM kills demands slab-granular \texttt{mmap}/\texttt{munmap} reclamation, a shrink-before-grow handshake, and clean-page-cache-aware working-set accounting.
  \item \textbf{Multi-tier eviction pathology:} Applying phase-aware eviction identically across a small Tier-1 DMA gateway and a larger Tier-2 DRAM pool triggers destructive re-promotion thrashing unless eviction roles are specialized by tier.
  \item \textbf{Write-through SSD amplification and dead KV zombies:} Stock \texttt{vLLM}'s \texttt{fs} tier mirrors every offloaded block to NVMe even when DRAM satisfies hits, while exited agents' KV blocks remain resident until overwritten by LRU pressure.
  \item \textbf{Pacing trade-offs across SLO regimes:} External concurrency gates prevent GPU preemption storms at extreme overcommit ($N=256$--$512$), yet naive gating adds queueing delay that degrades tight real-time ($\le 60\text{ s}$) SLOs on engines with native priority scheduling.
\end{enumerate}

This paper presents \texttt{CoPack} (\texttt{CoPack-Agents v0.0.2}), a zero-dependency Python systems layer for single-node Linux unified-memory hosts ($\text{TP}=1$). We make four contributions:
\begin{enumerate}
  \item \textbf{Cross-boundary physical memory conservation (\S\ref{sec:design-slabs}):} OS \texttt{mmap}/\texttt{munmap} KV slabs (\texttt{ElasticRAM\allowbreak SlabTierManager}) paired with dual-cacheline \texttt{BudgetSHM}~v2, shrink-before-grow handshakes, pinned-slot rollback, proportional burst control, and clean-cache-stripped \texttt{cgroup v2} telemetry.
  \item \textbf{Lifecycle-aware reclamation and selectable pacing (\S\ref{sec:design-lifecycle}--\ref{sec:design-pacing}):} Tier-specialized eviction (\texttt{low\_queue} / \texttt{auto\_belady}), proactive \texttt{PHASE\_CLOSED} reaping with dual-pinned compaction, write-on-evict \texttt{ExclusiveDisk\allowbreak SpillStore} (\texttt{POSIX\_\allowbreak FADV\_\allowbreak DONTNEED}), and \texttt{copackd} defaulting to unpaced pass-through (\texttt{--max-\allowbreak inflight 0}) with opt-in static smooth-WFQ pacing and opt-in engine-agnostic auto-pacing (\texttt{--pacing-\allowbreak auto-\allowbreak engage}).
  \item \textbf{End-to-end live DGX Spark evaluation (\S\ref{sec:eval-setup}--\ref{sec:results}):} Six matched-memory studies (\texttt{E1}--\texttt{E6}) answering five research questions across 7B FP8, 32B FP8, and multimodal VLM fleets, anchored by a zero-confounder six-way $60\text{ s}$ real-SLO density sweep (\texttt{E6}).
  \item \textbf{Four generalizable systems lessons (\S\ref{sec:lessons}):} Concrete design principles distilled from twelve hours of live unified-memory stress testing for future LLM serving engines.
\end{enumerate}

All code, unit tests, figure generators, and complete raw CSV/JSON/trace datasets are publicly available at \url{https://github.com/abhipatnala/copack-agents}.

\section{Motivation: Why Static Co-Location Fails}
\label{sec:problem}

Static partitioning forces an impossible compromise on unified-memory hosts. Consider an operator budgeting $24.0\text{ GiB}$ of host DRAM (outside model weights and GPU KV) for co-located sandboxes and offloaded KV cache. Under a dense $N=192$ coding fleet (\texttt{E1}), a sandbox-heavy split ($16\text{G}$ SB / $8\text{G}$ KV) avoids sandbox freezes but drives $233\text{ GiB}$ of NVMe KV reads; a KV-heavy split ($6\text{G}$ SB / $18\text{G}$ KV) suffers $588$ sandbox freezes and the slowest makespan; and a 50/50 split still reads $122\text{ GiB}$ from SSD at $N=192$ while stranding nearly half of sandbox DRAM on 32B workloads where KV demand dominates (\texttt{E4a}). Worse, agent fleets alternate between long-context reasoning waves and sudden multi-gigabyte build/test bursts; no static ratio fits both.

Even within an elastic pool, three secondary pathologies erode endurance and latency: (1)~stock \texttt{vLLM}'s inclusive \texttt{fs} tier mirrors every offloaded block to SSD even when DRAM serves most hits; (2)~finished agents leave zombie KV blocks pinned in DRAM until LRU evicts them; and (3)~external admission gates must balance preemption safety under extreme overcommit ($N=512$) against continuous-batching latency under tight ($\le 60\text{ s}$) SLOs.

\begin{figure*}[t]
  \centering
  \includegraphics[width=\textwidth]{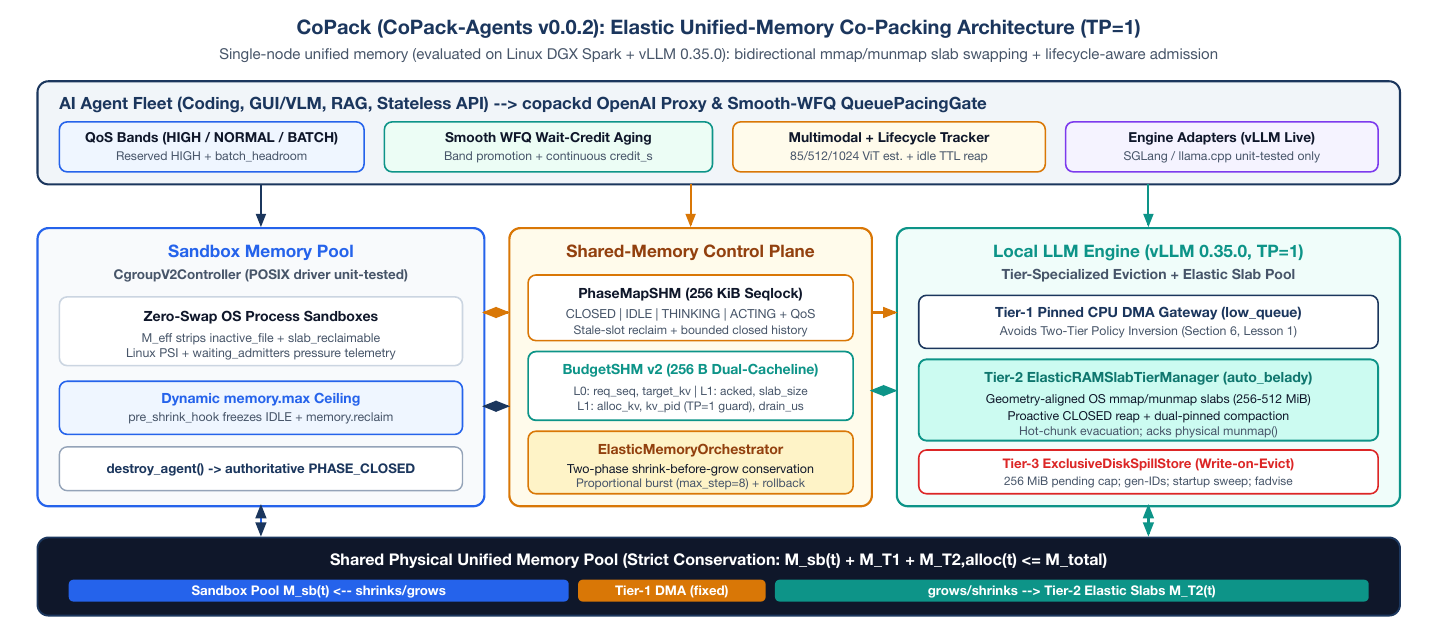}
  \caption{Architecture of \texttt{CoPack} (\texttt{v0.0.2}) on single-node unified-memory Linux hardware ($\text{TP}=1$). \texttt{copackd} defaults to unpaced native-priority pass-through (\texttt{--max-inflight 0}) with opt-in smooth-WFQ or engine-agnostic auto-pacing. \texttt{ElasticMemoryOrchestrator} enforces strict physical conservation ($M_{\text{sb}}(t) + M_{\text{T1}} + M_{\text{T2,alloc}}(t) \le M_{\text{total}}$) via shrink-before-grow handshakes over \texttt{BudgetSHM}~v2, while \texttt{vLLM} runs tier-specialized eviction (\texttt{low\_queue} on Tier-1, \texttt{auto\_belady} + proactive reap + exclusive disk spill on Tier-2).}
  \Description{Architecture diagram of CoPack v0.0.2 showing the copackd proxy, sandbox memory pool, shared-memory control plane (PhaseMapSHM and BudgetSHM v2), and local vLLM engine with Tier-1 DMA gateway, elastic Tier-2 mmap slabs, and exclusive disk spill.}
  \label{fig:arch}
\end{figure*}

\section{Design of CoPack (\texttt{v0.0.2})}
\label{sec:design}

Figure~\ref{fig:arch} illustrates \texttt{CoPack}'s architecture. All components use pure Python stdlib with zero external runtime dependencies and target single-node $\text{TP}=1$ hosts ($\text{TP}>1$ sharding is rejected fail-fast across three layers).

\subsection{Elastic \texttt{mmap}/\texttt{munmap} Slabs and Physical Conservation}
\label{sec:design-slabs}

Our Tier-2 manager (\texttt{ElasticRAM\allowbreak SlabTierManager}) implements \texttt{vLLM 0.35.0}'s \texttt{Secondary\allowbreak TierManager} interface atop an elastic slab pool (\texttt{ElasticSlabPool}). Memory is allocated and freed strictly in anonymous OS \texttt{mmap} slabs aligned to each model's exact 256-token KV chunk geometry ($256\text{ MiB}$ slabs for 7B FP8 / VLM BF16 at $98.4\%$ packing; $512\text{ MiB}$ slabs for 32B FP8 at $100\%$ packing), avoiding the $37.5\%$ internal fragmentation of naive fixed slabs on 32B--70B models. Calling \texttt{mm.close()} invokes kernel \texttt{munmap()}, immediately dropping \texttt{vLLM}'s OS \texttt{VmRSS}.

\paragraph{Per-Slot Pinning and Safe Drain Rollback.} Concurrent I/O threads synchronize via per-slot reference pins (\texttt{slot\_pins}), duplicate-put deduplication, and a slab \texttt{draining} gate. Before unmapping a victim slab, the pool waits for active DMA copies, evacuates high-value survivor chunks into non-draining slabs (or spills under urgent pressure), and calls \texttt{munmap()}. Because draining pinned slabs under saturated 32B or $N=512$ traffic can take $0.2$--$2.25\text{ s}$, the orchestrator enforces bounded timeouts and rolls back cleanly without risking OOMs.

\paragraph{Two-Phase Shrink-Before-Grow (\textup{\texttt{BudgetSHM}}~v2).} \texttt{ElasticMemory\allowbreak Orchestrator} and \texttt{vLLM} coordinate over \texttt{BudgetSHM}~v2, a $256\text{-byte}$ shared-memory block split into two isolated $128\text{-byte}$ seqlock cache lines: Line~0 (Coordinator $\to$ KV: target bytes, urgent flags, sequence number) and Line~1 (KV $\to$ Coordinator: acknowledged and physically allocated slab bytes, live hit/eviction counters, drain latency, and single-rank \texttt{kv\_pid}). Every resize preserves strict physical conservation:
\begin{equation}
  M_{\text{sb}}(t) + M_{\text{T1}} + M_{\text{T2,alloc}}(t) \;\le\; M_{\text{total}} \quad \forall t.
  \label{eq:conservation}
\end{equation}
For \texttt{SB}$\to$\texttt{KV} transfers, \texttt{CoPack} first freezes \texttt{IDLE} sandboxes, runs Linux 6.1+ \texttt{memory.reclaim}, and verifies the tightened \texttt{memory.max} before raising \texttt{target\_\allowbreak kv\_\allowbreak bytes}. For \texttt{KV}$\to$\texttt{SB} transfers, it lowers \texttt{target\_\allowbreak kv\_\allowbreak bytes} and waits until \texttt{BudgetSHM} confirms \emph{physical} \texttt{allocated\_\allowbreak kv\_\allowbreak bytes} $\le$ target (post-\texttt{munmap}) before raising \texttt{memory.max}. Proportional multi-slab steps ($\Delta \in [1, \text{max\_step\_slabs}]$) respond rapidly to admission bursts or Linux PSI~\cite{linux_cgroupv2_psi} spikes.

\paragraph{Clean-Cache-Stripped Working-Set Accounting.} Raw \texttt{cgroup v2} \texttt{memory.current} retains gigabytes of dead clean page cache from exited sandboxes (\S\ref{sec:lessons}). \texttt{CgroupV2Controller} therefore reads \texttt{memory.stat} and controls on non-reclaimable working memory:
\begin{equation}
\begin{aligned}
  M_{\text{eff}} = \max\!\Big(&\texttt{anon} + \texttt{shmem},\; \max\!\big(0,\; \texttt{memory.current} \\
  &- \texttt{inactive\_file} - \texttt{slab\_reclaimable}\big)\Big),
\end{aligned}
  \label{eq:eff-ram}
\end{equation}
while decoupling Tier-2 DRAM expansion from GPU HBM occupancy whenever a live Tier-2 peer is attached.

\subsection{Tier-Specialized Eviction, Reaping, and Exclusive Spill}
\label{sec:design-lifecycle}

\paragraph{Tier-Specialized Eviction.} Tier-1 is a transient DMA gateway that must protect imminent \texttt{PHASE\_THINKING} prefills, whereas Tier-2 is a multi-gigabyte retention pool preserving \texttt{PHASE\_ACTING} tool-execution contexts across turns. \texttt{CoPack} assigns \texttt{low\_queue} on Tier-1 and \texttt{auto\_belady}~\cite{belady1966min} on Tier-2 (auto-selected when elastic Tier-2 is active), preventing the \emph{Two-Tier Policy Inversion} pathology (\S\ref{sec:lessons}).

\paragraph{Proactive Reaping and Compaction.} An $O(k_{\text{agent}})$ inverted owner index inside \texttt{PhaseAware\allowbreak CachePolicy} lets a background watcher poll \texttt{PhaseMapSHM} every $0.25\text{ s}$ ($\approx 20\text{ ns}$, even standalone without \texttt{BudgetSHM}): it immediately evicts exclusive chunks owned by \texttt{PHASE\_CLOSED} agents (preserving \texttt{PHASE\_SHARED} prefix blocks), relocates survivors out of $<50\%$-full slabs using dual-pinned lock-free copies, and \texttt{munmap()}'s emptied slabs.

\paragraph{Write-on-Evict Exclusive Spill.} Replacing \texttt{vLLM}'s inclusive \texttt{fs} tier, \texttt{ExclusiveDisk\allowbreak SpillStore} writes to NVMe \emph{only} upon live Tier-2 DRAM eviction---eliminating write amplification for DRAM hits and closed sessions. Monotonic generation IDs (\texttt{<hash>.<gen>.kv}) eliminate unlink-vs-respill races, exact length checks reject torn files, a $256\text{ MiB}$ pending-write cap prevents heap OOMs during urgent shrinks, and \texttt{fdatasync} + \texttt{posix\_\allowbreak fadvise(\allowbreak POSIX\_\allowbreak FADV\_\allowbreak DONTNEED)} (default on Linux in \texttt{v0.0.2}) prevents spill files from polluting host page cache.

\subsection{Selectable Admission Pacing and \texttt{copackd} Proxy}
\label{sec:design-pacing}

Admission gating trades engine queue protection against external queueing wait. Rather than forcing one global policy, \texttt{copackd} (\texttt{copack-agents serve}) exposes three explicit admission regimes alongside base64-free multimodal token estimation, rolling-prefix warm detection (\texttt{msgs[:2]}), HMAC-SHA256 \texttt{cache\_salt} isolation, and automatic \texttt{idle\_\allowbreak close\_\allowbreak ttl\_s} reaping:
\begin{enumerate}
  \item \textbf{Unpaced pass-through (\texttt{--max-inflight 0}, default):} Dispatches straight into the backend's native scheduler with $0\text{ ms}$ gate wait while stamping VFT/QoS priorities and \texttt{PhaseMapSHM} phases. As \S\ref{sec:eval-rq1} shows, this is the best overall choice on native-priority engines (\texttt{vLLM --scheduling-\allowbreak policy priority}) under tight ($\le 60\text{ s}$) SLOs.
  \item \textbf{Static smooth-WFQ pacing (\texttt{--max-inflight C}, opt-in):} Bounds active concurrency to $C(t) \in [C_{\min}, C_{\max}]$ for extreme overcommit waves ($N=256$--$512$, batch budgets $\ge 300\text{ s}$). Per-band caps grant $C(t)+R_{\text{high}}$ to \texttt{HIGH}, $C(t)$ to \texttt{NORMAL}, and $C(t)-H_{\text{batch}}$ to un-aged \texttt{BATCH}. Inspired by WFQ/GPS~\cite{demers1989wfq,parekh1993gps}, once wait $w_i$ passes $W_{\text{batch}}$ or $W_{\text{cold}}$, requests promote into warm-\texttt{NORMAL} with continuous wait credit:
  \begin{equation}
    c_i(t) = \begin{cases}
      w_i & \text{if warm } \texttt{NORMAL}, \\
      w_i - W_{\text{cold}} & \text{if aged cold } \texttt{NORMAL}\;(w_i \ge W_{\text{cold}}), \\
      w_i - W_{\text{batch}} & \text{if aged } \texttt{BATCH}\;(w_i \ge W_{\text{batch}}),
    \end{cases}
    \label{eq:smooth-wfq}
  \end{equation}
  eliminating discontinuous timeout-cliff jumps where just-aged \texttt{BATCH} turns cut ahead of long-waiting \texttt{NORMAL} turns.
  \item \textbf{Opt-in engine-agnostic auto-pacing (\texttt{--pacing-\allowbreak auto-\allowbreak engage}, default off):} Designed to scale across 3B--70B models without engine-specific \texttt{/metrics} scrapes, it starts in $0$-gate bypass (\texttt{engaged=False}) and tracks an affine token-normalized TTFT baseline~\cite{brakmo1995vegas}:
  \begin{equation}
    \tilde{\tau}_i = \frac{\text{TTFT}_{\text{ms},i}}{L_{\text{new},i} + K_0} \quad (K_0 = 1024\text{ tok}),
    \label{eq:affine-ttft}
  \end{equation}
  where the $1024$-token floor prevents short warm turns from falsely inflating $\tilde{\tau}_i$ relative to long cold prefills. The gate self-engages on $\ge 3.0\times$ normalized latency inflation (raw EWMA $\ge 500\text{ ms}$), upstream timeout / HTTP \texttt{429}/\texttt{503}, or an optional KV-byte burst guard (\texttt{--pacing-\allowbreak max-\allowbreak inflight-\allowbreak kv-gb}); anchors $C(t)$ to $0.90\,C_{\text{sat}}$ (floor $C_{\min}=2$ for 32B/70B) with \texttt{aimd\_\allowbreak cooldown\_s=1.5 s}; keeps \texttt{HIGH} in bypass while shedding \texttt{BATCH} at $0.75\,C(t)$; and disengages after $5\text{ s}$ at $\le 1.6\times$. Optional backend \texttt{/metrics} stay off unless \texttt{--pacing-\allowbreak use-\allowbreak engine-\allowbreak metrics} is set.
\end{enumerate}

\paragraph{Portability Scope.} Pluggable backend and OS adapters (\texttt{SGLang\allowbreak Adapter}~\cite{zheng2024sglang}, \texttt{LlamaCpp\allowbreak Adapter}~\cite{gerganov2024llamacpp}, and \texttt{PortablePosix\allowbreak Driver}) are unit-tested against mocks; \emph{all live hardware measurements in this paper run exclusively on Linux NVIDIA DGX Spark with \textup{\texttt{vLLM 0.35.0}}}.

\section{Evaluation Methodology}
\label{sec:eval-setup}

All experiments execute on a single-node \textbf{NVIDIA DGX Spark} (\texttt{GB10} Blackwell, $121\text{ GiB}$ unified LPDDR5X, $0\text{ B}$ swap, $20$ ARM64 cores, Ubuntu Linux, \texttt{cgroup v2}) running Docker \texttt{vllm/\allowbreak vllm-openai:\allowbreak v0.35.0} ($\text{TP}=1$, \texttt{--enable-\allowbreak prefix-\allowbreak caching}, \texttt{--enforce-eager}). Between runs, containers, \texttt{/dev/shm/*}, and \texttt{/workspace/kvcache*} are wiped cleanly. Coding fleets run real AST-indexed Python sandboxes executing real \texttt{pytest} mutations across four cloned OSS repositories (\texttt{click}, \texttt{flask}, \texttt{requests}, \texttt{httpx}) inside a zero-swap \texttt{cgroup v2} slice with SHA-256 verification (running a deterministic turn script rather than executing LLM-generated patches). Physical NVMe I/O is measured directly on the resolved device-mapper block device (\texttt{dm-2}), and process RAM via \texttt{VmRSS} and \texttt{memory.stat}. Complete raw CSVs, JSON telemetry, and per-second traces are archived under \texttt{results/\allowbreak paper2\_\allowbreak dgx\_\allowbreak spark/} in our GitHub repository.

\paragraph{Two-Phase Controls and Explicit Disclosures.}
Every benchmark holds nominal host RAM ($M_{\text{sb}} + M_{\text{T1}} + M_{\text{T2}}$) strictly identical across configurations and reports both Engine TTFT and end-to-end User TTFT (\texttt{gate\_wait + engine\_ttft}). Our dataset spans two phases:
\begin{itemize}
  \item \textbf{Zero-Confounder Real-SLO Sweep (\texttt{E6}, \S\ref{sec:eval-rq1}):} Enforces \texttt{fadvise\_\allowbreak dontneed=True} (unmasked physical \texttt{dm-2} I/O), one unified $60\text{ s}$ end-to-end deadline (\texttt{gate\_wait + engine\_ttft + decode} $\le 60\text{ s}$) across all six arms, strict post-final-turn \texttt{VERIFY} ordering, and full controls (\texttt{Stock + Pacing}, \texttt{CoPack Unpaced}, \texttt{CoPack AutoPace}).
  \item \textbf{Broad Mechanism \& Generality Suite (\texttt{E1}--\texttt{E5}, \S\ref{sec:eval-rq2}--\S\ref{sec:eval-rq5}):} Executed earlier without \texttt{POSIX\_\allowbreak FADV\_\allowbreak DONTNEED} inside an uncapped Docker container and with \texttt{pacing\_\allowbreak gate.acquire()} outside the $600\text{ s}$ HTTP socket timeout (\texttt{Static 50/50} also ran unpaced in \texttt{E4a}/\texttt{E5b}). Consequently, Linux host page cache served part of buffered spill reads in \texttt{E1}/\texttt{E3}/\texttt{E4a} (while \texttt{E2-R4} and \texttt{E5a} had $0$ spills = zero confounder); we therefore report \emph{logical} spill GiB alongside physical \texttt{dm-2} GiB and never claim zero-error completion wins from confounded timeout placement.
\end{itemize}

\section{Experimental Results}
\label{sec:results}

We organize our live DGX Spark evaluation ($\approx 12\text{ h}$ total runtime, \texttt{seed=42}) around five research questions, leading with our cleanest zero-confounder real-SLO benchmark (\texttt{E6}) before examining bidirectional breathing, causal ablations, steady-state scaling, and 32B/VLM generality. Across all $16$ elastic traces, physical conservation (Eq.~\eqref{eq:conservation}) holds with \textbf{0 violations and 0 OOM kills}.

\subsection{RQ1: Real-SLO Density, Physical SSD Wear, and Pacing Regimes (\texttt{E6})}
\label{sec:eval-rq1}

\textbf{Key finding:} \emph{Under a strict $60\text{ s}$ end-to-end SLO with unmasked NVMe I/O (\textup{\texttt{fadvise\_\allowbreak dontneed=True}}), unpaced Elastic RAM + native \textup{\texttt{vLLM}} priority (\textup{\texttt{CoPack Unpaced}}) is the clear overall winner---doubling zero-error burst density ($32 \to 64$), slashing \textup{\texttt{HIGH}} tail latency $11.2\times$, passing all latency SLOs at overloaded $\lambda=1.0\text{/s}$, and cutting real physical SSD writes by $85.1\%$--$94.7\%$.}

\begin{figure*}[t]
  \centering
  \includegraphics[width=\textwidth]{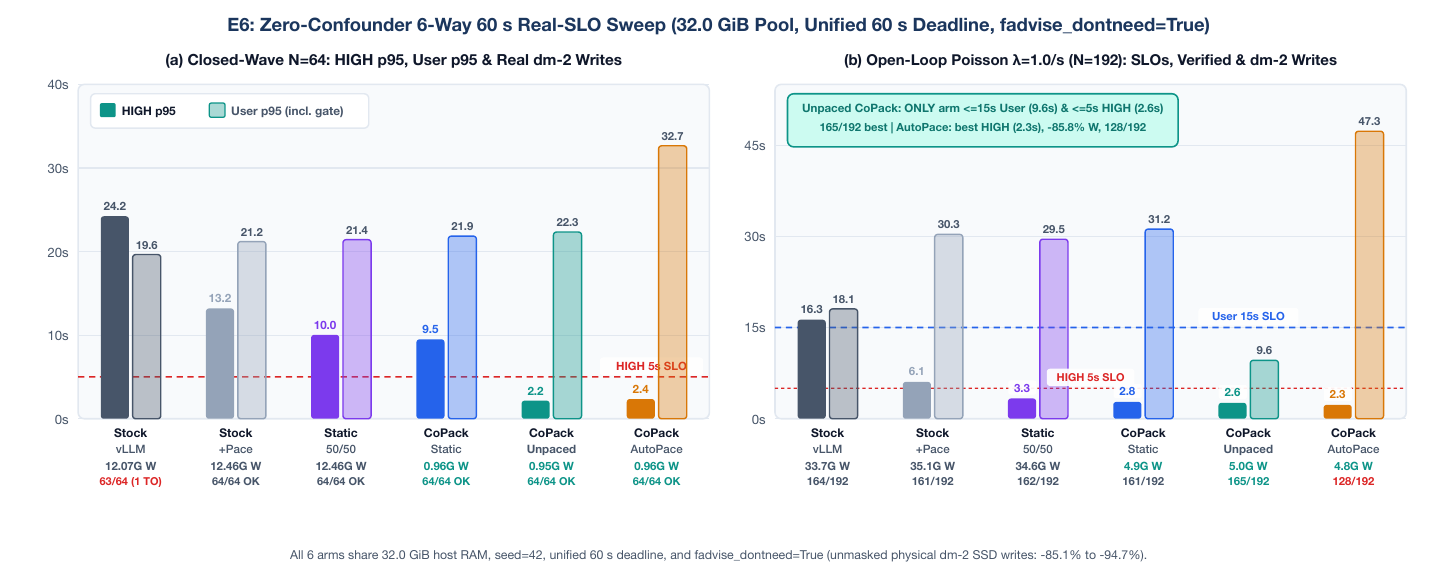}
  \caption{Experiment \texttt{E6} (RQ1): Zero-confounder six-way $60\text{ s}$ real-SLO sweep ($32.0\text{ GiB}$ pool, \texttt{fadvise\_dontneed=True}). (a)~At $N=64$, \texttt{CoPack Unpaced} achieves zero-error completion, $2.16\text{ s}$ \texttt{HIGH} p95 ($11.2\times$ below Stock, $6.1\times$ below \texttt{Stock + Pacing}), and $-92.1\%$ unmasked physical SSD writes. (b)~At overloaded $\lambda=1.0\text{/s}$, \texttt{CoPack Unpaced} is the \emph{only} arm satisfying both the $15\text{ s}$ User and $5\text{ s}$ \texttt{HIGH} SLOs while delivering the highest completion count.}
  \Description{Bar charts for Experiment E6 comparing six configurations at closed-wave N=64 and open-loop Poisson lambda=1.0/s on HIGH p95 latency, User p95 latency, completions, and physical dm-2 NVMe writes.}
  \label{fig:e6}
\end{figure*}

Experiment~\texttt{E6} compares six matched configurations in one $32.0\text{ GiB}$ host pool on \texttt{Qwen2.5-Coder-7B} FP8~\cite{hui2024qwen25coder} (\texttt{--gpu-\allowbreak memory-\allowbreak utilization 0.20}) under a unified $60\text{ s}$ hard deadline across Closed-Wave bursts ($N=32, 64, 96$) and Open-Loop Poisson arrivals ($N=192$ at $\lambda=0.5, 1.0\text{ agents/s}$), stopping once error rate exceeds $5\%$ (Table~\ref{tab:e6}, Figure~\ref{fig:e6}).

\begin{table*}[t]
\centering
\caption{Experiment \texttt{E6} (RQ1): Zero-confounder six-way $60\text{ s}$ real-SLO sweep ($32.0\text{ GiB}$ matched pool, \texttt{Qwen2.5-Coder-7B} FP8, unified $60\text{ s}$ deadline including gate wait, \texttt{fadvise\_dontneed=True}, $0$ OOMs across all $30$ cells). Full $N=32, 96$ and $\lambda=0.5\text{/s}$ rows are in the repository CSVs.}
\label{tab:e6}
\footnotesize
\setlength{\tabcolsep}{4.5pt}
\begin{tabular}{@{}lrrrrrrr@{}}
\toprule
\textbf{Closed-Wave $N=64$ (Zero-Error Knee)} & \textbf{Verified} & \textbf{Makespan} & \textbf{HIGH p95} & \textbf{NORM p95} & \textbf{User p95 (Gate)} & \textbf{dm-2 Write} & \textbf{$N_{\max}$ (0E / H5)} \\
\midrule
Stock \texttt{vLLM} (unpaced) & 63/64 (1 TO) & 215.9 s & 24.2 s & 19.5 s & 19.6 s (0.0 s) & 12.07 GiB & 32 / 0 \\
Stock \texttt{vLLM} + Pacing ($C=48$) & \textbf{64/64} & 205.3 s & 13.2 s & 20.2 s & 21.2 s (17.1 s) & 12.46 GiB & 64 / 0 \\
Static 50/50 + Pacing ($C=48$) & \textbf{64/64} & 209.1 s & 10.0 s & 19.5 s & 21.4 s (18.3 s) & 12.46 GiB & 64 / 32 \\
CoPack Static ($C=48$) & \textbf{64/64} & \textbf{202.9 s} & 9.50 s & 19.5 s & 21.9 s (17.0 s) & 0.96 GiB & 64 / 32 \\
\textbf{CoPack Unpaced ($C=0$, default)} & \textbf{64/64} & 214.3 s & \textbf{2.16 s} & \textbf{13.3 s} & 22.3 s (\textbf{0.0 s}) & \textbf{0.95 GiB} & \textbf{64 / 64} \\
CoPack AutoPace (opt-in, no \texttt{/metrics}) & \textbf{64/64} & 203.4 s & 2.35 s & 26.1 s & 32.7 s (30.1 s) & 0.96 GiB & \textbf{64 / 64} \\
\midrule
\textbf{Open-Loop Poisson $\lambda=1.0\text{/s}$ ($N=192$)} & \textbf{Verified} & \textbf{Makespan} & \textbf{HIGH p95} & \textbf{NORM p95} & \textbf{User p95 (Gate)} & \textbf{dm-2 Write} & \textbf{SLOs ($\le$5s / $\le$15s)} \\
\midrule
Stock \texttt{vLLM} (unpaced) & 164/192 & 370.5 s & 16.3 s & 17.5 s & 18.1 s (0.0 s) & 33.72 GiB & \xmark\ / \xmark \\
Stock \texttt{vLLM} + Pacing ($C=48$) & 161/192 & 391.0 s & 6.08 s & 21.9 s & 30.3 s (28.8 s) & 35.13 GiB & \xmark\ / \xmark \\
Static 50/50 + Pacing ($C=48$) & 162/192 & 379.4 s & 3.33 s & 24.7 s & 29.5 s (26.9 s) & 34.55 GiB & \cmark\ / \xmark \\
CoPack Static ($C=48$) & 161/192 & 374.4 s & 2.79 s & 27.3 s & 31.2 s (28.6 s) & 4.86 GiB & \cmark\ / \xmark \\
\textbf{CoPack Unpaced ($C=0$, default)} & \textbf{165/192} & \textbf{363.0 s} & 2.63 s & \textbf{5.42 s} & \textbf{9.61 s (0.0 s)} & 5.02 GiB & \textbf{\cmark\ / \cmark} \\
CoPack AutoPace (opt-in, no \texttt{/metrics}) & 128/192 & 415.6 s & \textbf{2.29 s} & 47.3 s & 47.3 s (46.8 s) & \textbf{4.79 GiB} & \cmark\ / \xmark \\
\bottomrule
\end{tabular}
\vspace{2pt}\par
\begin{minipage}{\textwidth}\footnotesize
At $N=32$ and $\lambda=0.5\text{/s}$, all six arms achieve $100\%$ completion ($0$ errors), with elastic \texttt{CoPack} cutting physical \texttt{dm-2} writes $-91.7\%$ ($0.54$ vs.\ $6.50\text{ GiB}$) and $-94.7\%$ ($2.03$--$2.04$ vs.\ $38.55\text{ GiB}$). At $\lambda=1.0\text{/s}$, GPU util is pegged at $91\%$--$95\%$ across all six arms ($115$--$123\text{ gen tok/s}$).
\end{minipage}
\end{table*}

Four clear conclusions follow from \texttt{E6}:
\begin{itemize}
  \item \textbf{True unmasked SSD endurance:} With \texttt{POSIX\_\allowbreak FADV\_\allowbreak DONTNEED} active on every spill I/O, all three elastic \texttt{CoPack} configurations cut real physical \texttt{dm-2} NVMe writes by \textbf{91.7\%--94.7\%} below saturation ($N=32, 64$ and $\lambda=0.5\text{/s}$) and \textbf{85.1\%--85.8\%} under overload ($\lambda=1.0\text{/s}$), reaping $10$--$92$ closed slabs per run.
  \item \textbf{Unpaced Elastic RAM beats static gating under $60\text{ s}$ SLOs:} Static $C=48$ gating imposed $17$--$29\text{ s}$ of external wait across both Stock and CoPack, starving continuous batching. Dropping the external gate while keeping elastic RAM, proactive reaping, and \texttt{vLLM}'s native priority queue (\texttt{CoPack Unpaced}) yields $64/64$ zero-error completion at $N=64$ (vs.\ Stock's timeout), $2.16\text{ s}$ \texttt{HIGH} p95 ($6.1\times$ faster than \texttt{Stock + Pacing}), and at overloaded $\lambda=1.0\text{/s}$ the best completions ($165/192$), fastest makespan ($363.0\text{ s}$), and the \emph{only} joint pass of $5\text{ s}$ \texttt{HIGH} ($2.63\text{ s}$) and $15\text{ s}$ User ($9.61\text{ s}$) SLOs.
  \item \textbf{Single-GPU compute ceiling:} At $N=96$ and $\lambda=1.0\text{/s}$, one \texttt{GB10} saturates at $91\%$--$95\%$ GPU utilization ($\approx 120\text{ gen tok/s}$), capping strict-$60\text{ s}$ steady-state arrival rate between $0.5$ and $1.0\text{ agents/s}$ across every baseline ($0$ OOMs everywhere).
  \item \textbf{Honest opt-in auto-pacing trade-off:} Running $100\%$ engine-agnostically (zero \texttt{/metrics} reads), \texttt{CoPack AutoPace} cleanly self-engaged and disengaged on every run ($1$--$3$ cycles per point) and achieved the tightest overload \texttt{HIGH} tail ($2.29$--$2.46\text{ s}$) and lowest SSD writes ($2.03$/$4.79\text{ GiB}$). However, learning $C_{\text{sat}}$ from pre-saturation ramp-up watermarks underestimated \texttt{vLLM}'s true batch capacity ($C_{\text{sat}}=22$--$29$ vs.\ $48+$), adding $30$--$47\text{ s}$ gate wait to \texttt{NORMAL}/\texttt{BATCH} ($128/192$ at $\lambda=1.0\text{/s}$). This directly motivates shipping \texttt{--max-\allowbreak inflight 0} as default and \texttt{--pacing-\allowbreak auto-\allowbreak engage} strictly as an opt-in flag.
\end{itemize}

\subsection{RQ2: Bidirectional Elastic Breathing Under Phase Shifts (\texttt{E3})}
\label{sec:eval-rq2}

\textbf{Key finding:} \emph{\textup{\texttt{CoPack}} shifts $14\text{ GiB}$ of physical host memory bidirectionally between KV slabs and sandboxes in $4.2\text{ s}$ with zero conservation violations, cutting total makespan $-8.4\%$ and logical KV disk reads $-90.8\%$ versus \textup{\texttt{Static 50/50}}.}

\begin{figure*}[t]
  \centering
  \includegraphics[width=\textwidth]{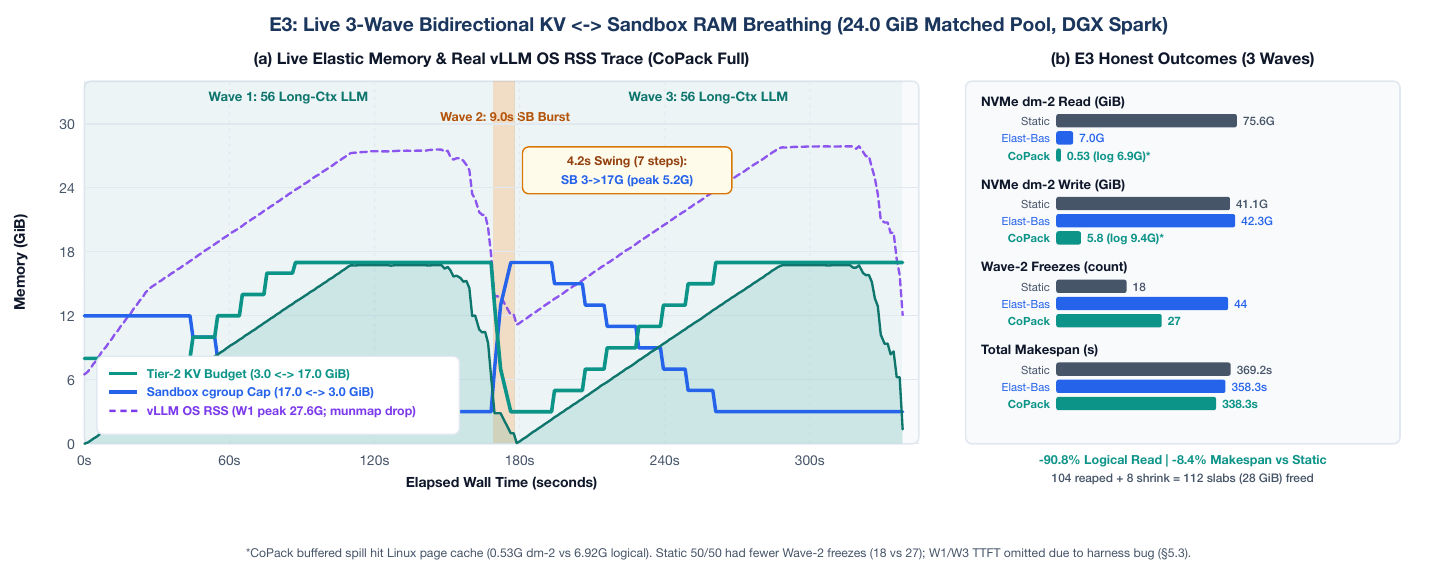}
  \caption{Experiment \texttt{E3} (RQ2): Live 3-wave bidirectional KV$\leftrightarrow$Sandbox breathing ($24.0\text{ GiB}$ matched pool). (a)~Sub-second trace showing $3.0 \leftrightarrow 17.0\text{ GiB}$ swings in both directions and measured \texttt{vLLM} OS RSS stepping down with \texttt{munmap()}. (b)~Outcome comparison across \texttt{Static 50/50}, \texttt{Elastic-Basic}, and \texttt{CoPack} (W1/W3 TTFT omitted due to a Phase~I harness logging bug now fixed in \texttt{v0.0.2}).}
  \Description{Time-series memory trace and bar chart for Experiment E3 showing bidirectional 3 to 17 GiB shifts between Tier-2 KV slabs and sandbox cgroup cap across three waves.}
  \label{fig:e3}
\end{figure*}

Experiment~\texttt{E3} alternates three waves inside one matched $24.0\text{ GiB}$ pool: Wave~1 launches $56$ long-context LLM agents ($48$ close, $8$ stay hot); Wave~2 injects an $80$-sandbox coding burst alongside the $8$ survivors; Wave~3 launches $56$ new LLM agents (Figure~\ref{fig:e3}).

During Wave~1, \texttt{CoPack} expanded Tier-2 KV from $8 \to 17\text{ GiB}$ in proportional $2\text{ GiB}$ steps. Before Wave~2 arrived, proactive reaping purged closed Wave-1 KV down to $3.1\text{ GiB}$; within \textbf{4.2\,s} of the sandbox burst, the orchestrator swung the sandbox cap from $3.0 \to 17.0\text{ GiB}$ while unmapping Tier-2 down to $3.0\text{ GiB}$ ($112$ slabs / $28.0\text{ GiB}$ freed across the run, including one safe pinned-slot rollback and $2$ live survivor evacuations), then flowed memory back to $17.0\text{ GiB}$ KV for Wave~3. Compared against \texttt{Static 50/50} ($369.2\text{ s}$), \texttt{CoPack} cut total makespan by \textbf{8.4\%} ($338.3\text{ s}$) and logical KV disk reads by \textbf{90.8\%} ($75.6 \to 6.9\text{ GiB}$).

\emph{Honest trade-off:} Wave~2 lasted only $9\text{ s}$ ($5.2\text{ GiB}$ live sandbox peak). Because \texttt{Static 50/50} held $12\text{ GiB}$ pre-allocated for sandboxes whereas \texttt{CoPack} grew reactively from $3\text{ GiB}$, Static suffered fewer Wave-2 freezes ($18$ vs.\ $27$) and faster wake p95 ($5.04$ vs.\ $6.93\text{ s}$), though \texttt{CoPack} still beat \texttt{Elastic-Basic} ($44$ freezes, $9.11\text{ s}$ wake).

\subsection{RQ3: Matched-Memory Efficiency and Mechanism Ablation (\texttt{E1} \& \texttt{E2})}
\label{sec:eval-rq3}

\textbf{Key finding:} \emph{Against every static split in a matched $24.0\text{ GiB}$ pool (\textup{\texttt{E1}}), \textup{\texttt{CoPack}} slashes logical KV disk reads $84.9\%$--$93.4\%$; single-factor ablation (\textup{\texttt{E2}}) isolates each mechanism's causal share---exclusive spill cuts SSD writes $-71.0\%$, proportional control cuts resizes $3.6\times$, and smooth-WFQ aging cuts \textup{\texttt{BATCH}} p95 $-64.3\%$.}

\begin{figure*}[t]
  \centering
  \includegraphics[width=\textwidth]{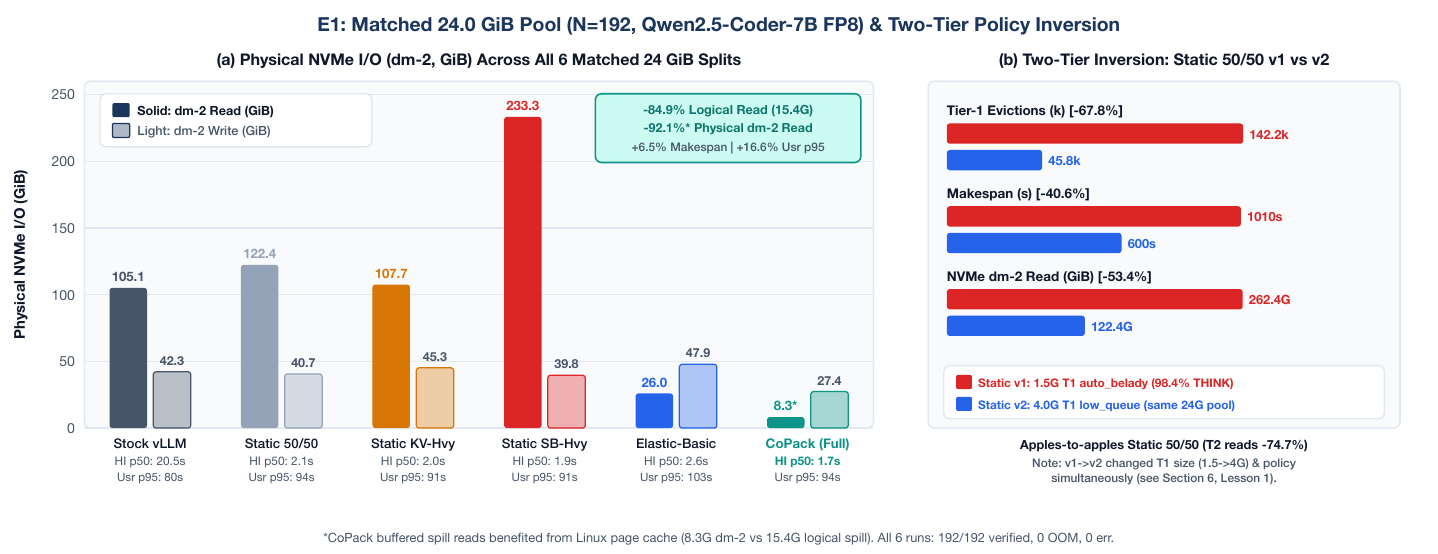}
  \caption{Experiment \texttt{E1} (RQ3) and Two-Tier Policy Inversion evidence. (a)~Matched $24.0\text{ GiB}$ NVMe read comparison. (b)~Apples-to-apples \texttt{Static 50/50} v1 ($1.5\text{ GiB}$ Tier-1 \texttt{auto\_belady}) vs.\ v2 ($4.0\text{ GiB}$ Tier-1 \texttt{low\_queue}): $-67.8\%$ evictions and $-40.6\%$ makespan (\S\ref{sec:lessons}).}
  \Description{Bar charts for Experiment E1 showing physical NVMe reads across six 24 GiB splits and the Two-Tier Policy Inversion ablation comparing auto\_belady versus low\_queue on Tier-1.}
  \label{fig:e1}
\end{figure*}

\begin{figure*}[t]
  \centering
  \includegraphics[width=\textwidth]{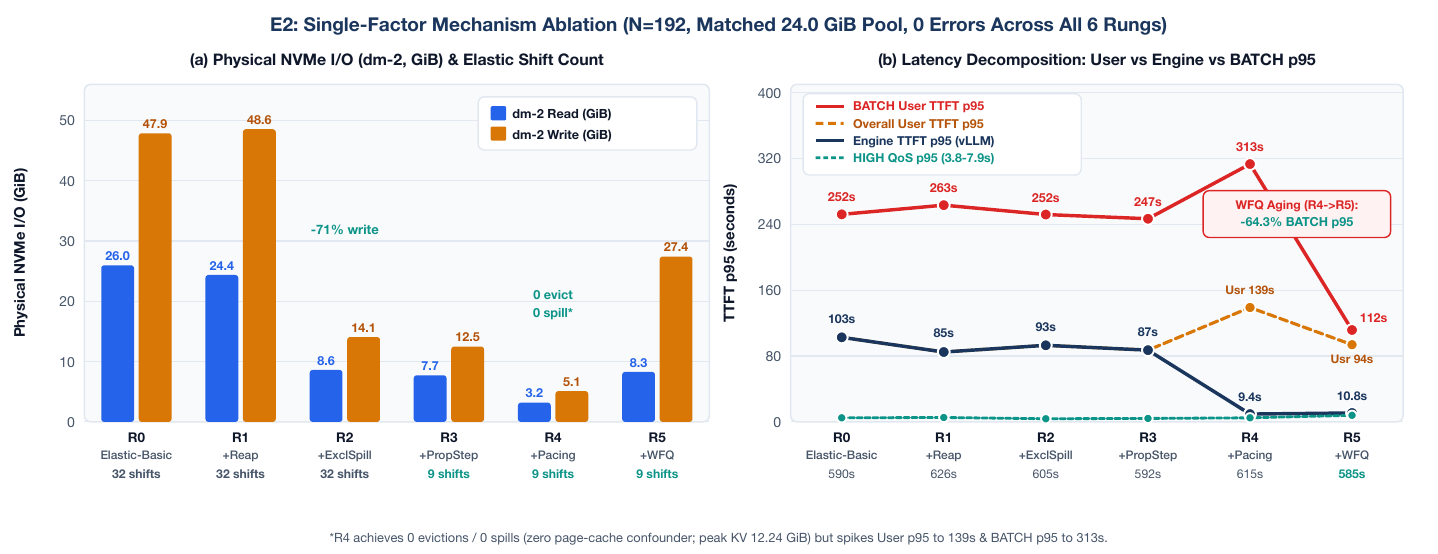}
  \caption{Experiment \texttt{E2} (RQ3): Single-factor mechanism ablation across \texttt{R0}--\texttt{R5}. Exclusive spill (\texttt{R2}) eliminates write-through duplication, proportional steps (\texttt{R3}) cut shifts $3.6\times$, unaged pacing (\texttt{R4}) achieves $0$ spills at severe \texttt{BATCH} starvation ($313\text{ s}$), and smooth WFQ (\texttt{R5}) cuts \texttt{BATCH} p95 $-64.3\%$ and achieves the fastest makespan.}
  \Description{Ablation ladder chart for Experiment E2 across configurations R0 through R5 showing physical NVMe I/O, elastic shifts, and TTFT p95 decomposition.}
  \label{fig:e2}
\end{figure*}

Table~\ref{tab:e1e2} and Figures~\ref{fig:e1}--\ref{fig:e2} summarize our $N=192$ coding-fleet comparison ($858$ turns, $192/192$ verified, $0$ errors across all runs). In \texttt{E1}, \texttt{CoPack} beats all three static splits on both makespan ($585.3$ vs.\ $597$--$615\text{ s}$) and logical KV disk reads ($15.4$ vs.\ $102$--$232\text{ GiB}$), while cutting logical KV reads $-84.9\%$ and \texttt{HIGH} p95 $10.6\times$ relative to Stock \texttt{vLLM}. Honestly, however, out-of-tree Tier-1$\leftrightarrow$Tier-2 DRAM copying ($214\text{ GiB}$ transferred) plus external pacing wait ($90.9\text{ s}$ p95) adds $+6.5\%$ makespan and $+16.6\%$ overall User TTFT p95 relative to uncontended Stock \texttt{vLLM}---a copy tax we analyze in \S\ref{sec:lessons}.

\begin{table*}[t]
\centering
\caption{Experiments \texttt{E1} \& \texttt{E2} (RQ3): Matched $24.0\text{ GiB}$ pool at $N=192$ ($858$ turns, $192/192$ verified, $0$ errors across all rows). Top: static splits vs.\ \texttt{CoPack}. Bottom: single-factor ablation from \texttt{R0} to \texttt{R5}. Full per-tier counters are in \texttt{results/paper2\_dgx\_spark/}.}
\label{tab:e1e2}
\footnotesize
\setlength{\tabcolsep}{4.5pt}
\begin{tabular}{@{}lrrrrrrr@{}}
\toprule
\textbf{Condition ($24.0\text{ GiB}$ matched, $N=192$)} & \textbf{Makespan} & \textbf{User p95 (Eng)} & \textbf{HIGH p95} & \textbf{BATCH p95} & \textbf{Logical KV R} & \textbf{dm-2 R / W} & \textbf{Shf} \\
\midrule
Stock \texttt{vLLM} (12G SB / 12G T1 + \texttt{fs}) & \textbf{549.6 s} & \textbf{80.4 s} (80.4 s) & 83.8 s & \textbf{77.6 s} & 101.8 GiB & 105.1 / 42.3 GiB & 0 \\
Static 50/50 (12G SB / 4G+8G + \texttt{fs}, paced) & 599.6 s & 94.4 s (26.1 s) & 4.4 s & 108.3 s & 120.4 GiB & 122.4 / 40.7 GiB & 0 \\
Static SB-Hvy (16G SB / 4G+4G + \texttt{fs}, paced) & 597.0 s & 90.7 s (23.1 s) & 4.4 s & 105.2 s & 232.0 GiB & 233.3 / 39.8 GiB & 0 \\
Static KV-Hvy (6G SB / 4G+14G + \texttt{fs}, paced) & 615.2 s & 91.5 s (21.8 s) & \textbf{4.3 s} & 112.2 s & 102.4 GiB & 107.7 / 45.3 GiB & 0 \\
\midrule
R0: Elastic-Basic (\texttt{step=1}, lazy, \texttt{fs}, unpaced) & 590.5 s & 102.7 s (102.7 s) & 5.0 s & 252.1 s & 18.2 GiB & 26.0 / 47.9 GiB & 32 \\
R1: +Proactive Reap \& Compact ($82$ slabs freed) & 625.6 s & 84.9 s (84.9 s) & 5.2 s & 263.4 s & 16.0 GiB & 24.4 / 48.6 GiB & 32 \\
R2: +Exclusive Write-on-Evict Spill & 605.2 s & 93.0 s (93.0 s) & \textbf{3.9 s} & 251.9 s & 2.8 GiB & 8.6 / 14.1 GiB & 32 \\
R3: +Proportional Multi-Slab Steps & 592.1 s & 87.1 s (87.1 s) & 4.1 s & 246.7 s & 2.3 GiB & 7.7 / 12.5 GiB & \textbf{9} \\
R4: +Pacing Unaged ($0$ evictions, $0$ spills$^\dagger$) & 614.6 s & 139.0 s (\textbf{9.4 s}) & 4.9 s & 313.3 s & \textbf{0.0 GiB} & \textbf{3.2 / 5.1 GiB} & \textbf{9} \\
\textbf{R5: +Smooth WFQ Aging (CoPack Full)} & \textbf{585.3 s} & 93.8 s (10.8 s) & 7.9 s & 111.7 s & 15.4 GiB & 8.3$^*$ / 27.4 GiB & \textbf{9} \\
\bottomrule
\end{tabular}
\vspace{2pt}\par
\begin{minipage}{\textwidth}\footnotesize
$^*$Phase~I buffered spill reads hit Linux page cache (\S\ref{sec:eval-setup}); compare \textbf{Logical KV R} ($-84.9\%$ vs.\ Stock). $^\dagger$R4 has $0$ spills (zero page-cache confounder).
\end{minipage}
\end{table*}

The single-factor ladder (\texttt{R0}$\to$\texttt{R5}) pinpoints each mechanism's role cleanly: proactive reaping (\texttt{R1}) cuts Tier-2 evictions $9.3\times$ ($82$ slabs freed) yet cannot stop inclusive \texttt{fs} from mirroring $48.6\text{ GiB}$ of SSD writes; replacing \texttt{fs} with exclusive spill (\texttt{R2}) drops physical NVMe writes by \textbf{71.0\%}; proportional steps (\texttt{R3}) cut resize shifts $3.6\times$ ($32 \to 9$); unaged pacing (\texttt{R4}) reaches \textbf{0 evictions and 0 disk spills} (zero page-cache confounder, $-88.0\%$ SSD writes) but starves \texttt{BATCH} to $313.3\text{ s}$; and smooth WFQ aging (\texttt{R5}) slashes \texttt{BATCH} p95 by \textbf{64.3\%} ($111.7\text{ s}$) and reaches the fastest makespan ($585.3\text{ s}$) while trading $15.4\text{ GiB}$ of exclusive spills as aged \texttt{BATCH} turns overlap with \texttt{NORMAL}.

\subsection{RQ4: Steady-State Endurance and \texorpdfstring{$N=512$}{N=512} Overcommit (\texttt{E5a} \& \texttt{E5b})}
\label{sec:eval-rq4}

\textbf{Key finding:} \emph{Under continuous open-loop arrivals (\textup{\texttt{E5a}}), proactive reaping achieves zero drift, zero disk spills, and $-94.5\%$ physical SSD writes; at extreme $N=512$ overcommit (\textup{\texttt{E5b}}), elastic swapping cuts logical KV reads $-84.7\%$ while highlighting the fairness--write-endurance trade-off.}

\begin{figure*}[t]
  \centering
  \includegraphics[width=\textwidth]{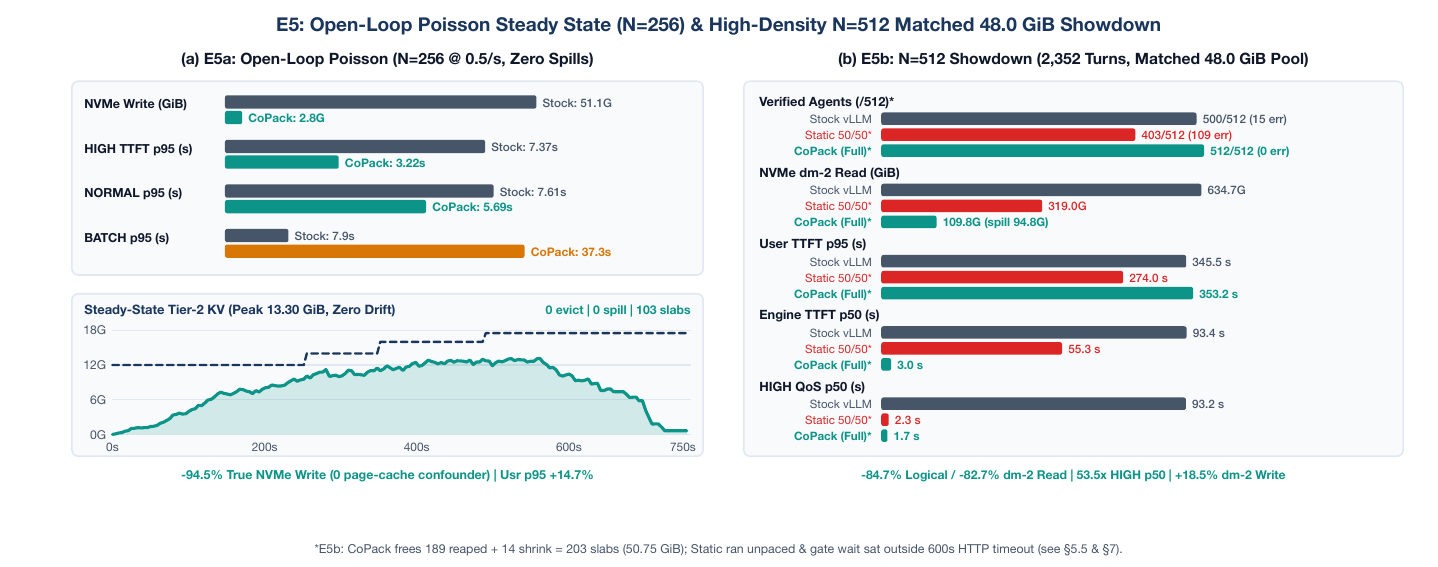}
  \caption{Experiment \texttt{E5} (RQ4): (a)~Confounder-free steady-state \texttt{E5a} holds Tier-2 below $13.3\text{ GiB}$ with $0$ spills and $-94.5\%$ physical SSD writes. (b)~High-density $N=512$ showdown (\texttt{E5b}) cuts logical KV reads $-84.7\%$ ($-82.7\%$ \texttt{dm-2}) and \texttt{HIGH} p50 $53.5\times$.}
  \Description{Two-panel chart for Experiment E5 showing steady-state Tier-2 memory trace and write reductions in E5a, and N=512 NVMe reads and latencies in E5b.}
  \label{fig:e5}
\end{figure*}

Table~\ref{tab:e5} and Figure~\ref{fig:e5} evaluate continuous open-loop Poisson traffic (\texttt{E5a}, $N=256$ at $0.5\text{/s}$ in $32.0\text{ GiB}$) and extreme single-wave density (\texttt{E5b}, $N=512$, $66.3\text{ GiB}$ nominal sandbox RAM in $48.0\text{ GiB}$).

\begin{table*}[t]
\centering
\caption{Experiment \texttt{E5} (RQ4): Zero-spill open-loop Poisson steady state (\texttt{E5a}, $32\text{ GiB}$) and high-density $N=512$ overcommit (\texttt{E5b}, $48\text{ GiB}$).}
\label{tab:e5}
\footnotesize
\setlength{\tabcolsep}{4.5pt}
\begin{tabular}{@{}lrrrrrrr@{}}
\toprule
\textbf{Suite \& Condition} & \textbf{Verified (Err)} & \textbf{Makespan} & \textbf{User p95 (Eng)} & \textbf{HIGH p95} & \textbf{BATCH p95} & \textbf{Logical KV R} & \textbf{dm-2 R / W} \\
\midrule
E5a: Stock \texttt{vLLM} (16G / 16G + \texttt{fs}) & 256/256 (0) & \textbf{735.9 s} & \textbf{7.67 s} (7.67 s) & 7.37 s & \textbf{7.9 s} & 4.09 GiB & 4.13 / 51.14 GiB \\
\textbf{E5a: CoPack (32G, $0$ spills, $103$ slabs)} & \textbf{256/256 (0)} & 755.3 s & 8.80 s (\textbf{4.46 s}) & \textbf{3.22 s} & 37.3 s & \textbf{0.00 GiB} & \textbf{0.96 / 2.83 GiB} \\
\midrule
E5b: Stock \texttt{vLLM} (24G / 24G + \texttt{fs}) & 500/512 (15)$^\dagger$ & 1,356.7 s$^\ddagger$ & \textbf{345.5 s} (345.5 s) & 353.2 s & \textbf{318.1 s} & 621.2 GiB & 634.7 / \textbf{119.6 GiB} \\
E5b: Static 50/50 (unpaced$^\dagger$, 24G / 4+20G) & 403/512 (109)$^\dagger$ & 1,243.8 s$^\ddagger$ & 274.0 s (274.0 s) & \textbf{5.8 s} & 1.3 s$^\dagger$ & 308.9 GiB & 319.0 / 95.8 GiB \\
\textbf{E5b: CoPack (48G, $203$ slabs freed)} & \textbf{512/512 (0)}$^\dagger$ & 1,540.3 s & 353.2 s (\textbf{28.0 s}) & 19.1 s & 430.2 s & \textbf{94.8 GiB} & \textbf{109.8} / 141.6 GiB \\
\bottomrule
\end{tabular}
\vspace{2pt}\par
\begin{minipage}{\textwidth}\footnotesize
$^\ddagger$Aborted early by socket timeouts. $^\dagger$Phase~I timeout-placement confounder: gate wait sat outside the $600\text{ s}$ socket timeout while Static ran unpaced (\S\ref{sec:eval-setup}).
\end{minipage}
\end{table*}

\paragraph{Confounder-Free Steady State (\texttt{E5a}).} Across an $8.5\text{-minute}$ stream generating $\approx 50\text{ GiB}$ of cumulative KV, proactive reaping recycled $103$ slabs ($25.8\text{ GiB}$), holding live Tier-2 memory flat below $13.3\text{ GiB}$ with \textbf{0 evictions and 0 disk spills}. True physical NVMe writes dropped \textbf{-94.5\%} ($51.1 \to 2.83\text{ GiB}$), \texttt{HIGH} p95 improved $2.3\times$ ($3.22\text{ s}$), and \texttt{NORMAL} p95 dropped $-25.1\%$ ($5.69\text{ s}$), trading $+2.6\%$ makespan, $+14.7\%$ overall User p95, and $4.7\times$ slower \texttt{BATCH} p95.

\paragraph{Extreme Overcommit (\texttt{E5b}, $N=512$).} Executing $21$ bidirectional shifts ($14$ \texttt{SB}$\to$\texttt{KV}, $7$ \texttt{KV}$\to$\texttt{SB}) and freeing $203$ slabs ($50.8\text{ GiB}$), \texttt{CoPack} served $526\text{ GiB}$ from Tier-2 DRAM and cut logical KV reads by \textbf{84.7\%} ($-82.7\%$ physical \texttt{dm-2}) and \texttt{HIGH} p95 $18.5\times$. Honest trade-offs: completing all $2{,}352$ turns with aged \texttt{BATCH} overlap raised physical SSD writes $+18.5\%$ vs.\ Stock's aborted run and nudged User p95 $+2.2\%$; per \S\ref{sec:eval-setup}, we do not claim a zero-error completion advantage from \texttt{E5b}'s un-unified $600\text{ s}$ socket timeout.

\subsection{RQ5: 32B Model Scaling and Multimodal VLM Generality (\texttt{E4a} \& \texttt{E4b})}
\label{sec:eval-rq5}

\textbf{Key finding:} \emph{Geometry-aligned $512\text{ MiB}$ slabs scale seamlessly to 64-layer \textup{\texttt{Qwen2.5-32B-FP8}} ($2.80\text{ TiB}$ Tier-2 hits, $-83.3\%$ logical KV reads), while standalone \textup{\texttt{copackd}} cuts multimodal VLM \textup{\texttt{HIGH}} alerts $31\times$ with zero client edits---yet tight slot caps regress cold \textup{\texttt{GUI}}/\textup{\texttt{API}} traffic.}

\begin{figure*}[t]
  \centering
  \includegraphics[width=\textwidth]{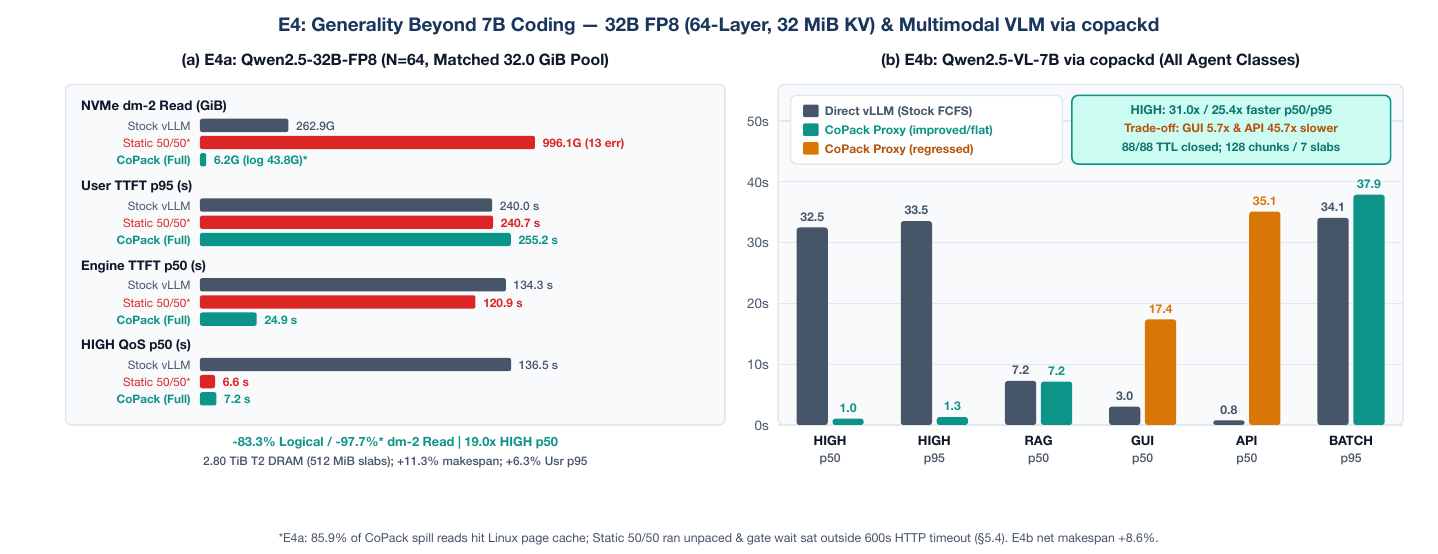}
  \caption{Experiment \texttt{E4} (RQ5): (a)~On 64-layer \texttt{Qwen2.5-32B-FP8}, \texttt{CoPack} serves $2.80\text{ TiB}$ from Tier-2 DRAM and cuts logical KV reads $-83.3\%$ while paying an $+11.3\%$ makespan copy tax. (b)~On live \texttt{Qwen2.5-VL-7B} via \texttt{copackd}, \texttt{HIGH} alerts speed up $31\times$ while tight \texttt{max\_inflight=16} regresses cold \texttt{GUI} and \texttt{API} classes.}
  \Description{Two-panel chart for Experiment E4 showing 32B FP8 NVMe reads and latencies in E4a, and multimodal VLM per-class latencies in E4b.}
  \label{fig:e4}
\end{figure*}

Table~\ref{tab:e4} and Figure~\ref{fig:e4} test larger model geometry (\texttt{E4a}, \texttt{RedHatAI/\allowbreak Qwen2.5-32B-Instruct-FP8-dynamic}~\cite{qwen2024qwen25}, $32\text{ MiB}$ KV blocks, $N=64$ in $32.0\text{ GiB}$) and non-coding multimodal serving (\texttt{E4b}, \texttt{Qwen2.5-VL-7B-Instruct}~\cite{bai2025qwen25vl}, $88$ mixed GUI, RAG, API, alert, and batch agents via standalone \texttt{copackd}).

\begin{table*}[t]
\centering
\caption{Experiment \texttt{E4} (RQ5): Generality across 64-layer 32B FP8 (\texttt{E4a}, $32\text{ GiB}$ pool) and live multimodal VLM via standalone \texttt{copackd} (\texttt{E4b}, $88$ agents, $20\text{ GiB}$ KV pool).}
\label{tab:e4}
\footnotesize
\setlength{\tabcolsep}{4.5pt}
\begin{tabular}{@{}lrrrrrrr@{}}
\toprule
\textbf{E4a: Qwen2.5-32B-FP8 ($N=64$, $32\text{ GiB}$)} & \textbf{Verified (Err)} & \textbf{Makespan} & \textbf{User p95 (Eng)} & \textbf{HIGH p95} & \textbf{BATCH p95} & \textbf{Logical KV R} & \textbf{dm-2 R / W} \\
\midrule
Stock \texttt{vLLM} (16G / 16G + \texttt{fs}) & 64/64 (0) & \textbf{1,585.8 s} & \textbf{240.0 s} (240.0 s) & 254.8 s & \textbf{234.2 s} & 262.9 GiB & 262.9 / 53.9 GiB \\
Static 50/50 (unpaced$^\dagger$, 16G / 4+12G) & 51/64 (13)$^\dagger$ & 1,980.7 s & 240.7 s (240.7 s) & \textbf{15.9 s} & 6.7 s$^\dagger$ & 996.1 GiB & 996.1 / 46.4 GiB \\
\textbf{CoPack (512M slabs, $65$ slabs freed)} & \textbf{64/64 (0)}$^\dagger$ & 1,765.4 s & 255.2 s (\textbf{113.4 s}) & 38.6 s & 291.3 s & \textbf{43.8 GiB} & \textbf{6.2$^*$ / 39.7 GiB} \\
\midrule
\textbf{E4b: Qwen2.5-VL-7B ($88$ agents, $20\text{ GiB}$)} & \textbf{Active Time} & \textbf{HIGH p50/p95} & \textbf{RAG p50} & \textbf{GUI p50} & \textbf{API p50} & \textbf{BATCH p95} & \textbf{Reap / Slabs} \\
\midrule
Direct \texttt{vLLM} (Stock FCFS) & \textbf{52.8 s} & 32.5 / 33.5 s & 7.2 s & \textbf{3.0 s} & \textbf{0.77 s} & \textbf{34.1 s} & 0 / 0 \\
\textbf{CoPack Proxy (\texttt{copackd}, $C=16$)} & 57.3 s (+8.6\%) & \textbf{1.05 / 1.32 s} & \textbf{7.2 s} & 17.4 s & 35.1 s & 37.9 s & \textbf{128 / 7} \\
\bottomrule
\end{tabular}
\vspace{2pt}\par
\begin{minipage}{\textwidth}\footnotesize
$^*$Buffered spill reads in \texttt{E4a} hit Linux page cache ($85.9\%$); compare \textbf{Logical KV R} ($-83.3\%$ vs.\ Stock). $^\dagger$Phase~I un-unified timeout confounder (\S\ref{sec:eval-setup}).
\end{minipage}
\end{table*}

On 32B FP8 (\texttt{E4a}), sandboxes peaked at just $8.25\text{ GiB}$ while KV demand hit $\approx 47\text{ GiB}$. \texttt{CoPack} dynamically shifted $13$ slabs to Tier-2 ($24\text{ GiB}$ KV), served \textbf{2.80 TiB} from DRAM ($100\%$ slab packing, $65$ slabs freed), cut logical KV reads by \textbf{83.3\%}, and cut \texttt{HIGH} p95 $6.6\times$, while paying an $+11.3\%$ makespan copy tax ($+6.3\%$ User p95) versus Stock. On multimodal \texttt{Qwen2.5-VL-7B} (\texttt{E4b}), zero-client-change \texttt{copackd} cut \texttt{HIGH} p50/p95 \textbf{31.0$\times$ / 25.4$\times$} ($1.05/1.32\text{ s}$), held \texttt{RAG} flat ($7.2\text{ s}$), and TTL-reaped $88/88$ sessions ($7$ slabs freed), yet reserving $8$ of \texttt{max\_inflight=16} slots for \texttt{HIGH} severely slowed cold rolling \texttt{GUI} ($5.7\times$) and stateless \texttt{API} ($45.7\times$) classes---further reinforcing why tight static gating should never be default.

\section{Design Lessons for Unified-Memory Serving}
\label{sec:lessons}

Twelve hours of live DGX Spark stress testing surfaced four generalizable systems principles for any unified-memory LLM co-location stack (summarized in Table~\ref{tab:lessons}).

\begin{table*}[t]
\centering
\caption{Summary of generalizable systems lessons distilled from live NVIDIA DGX Spark stress testing (\texttt{E1}--\texttt{E6}).}
\label{tab:lessons}
\footnotesize
\begin{tabular}{@{}p{2.9cm}p{4.3cm}p{4.2cm}p{4.6cm}@{}}
\toprule
\textbf{Lesson} & \textbf{Observed Pathology} & \textbf{Root Cause} & \textbf{Actionable Design Rule} \\
\midrule
\textbf{1. Tier-Specialized Eviction} & Stacking \texttt{auto\_belady} on Tier-1 + Tier-2 doubled makespan ($1{,}010\text{ s}$, $98.4\%$ \texttt{THINKING} evictions; Fig.~\ref{fig:e1}b). & Small DMA staging tier evicted imminent prefills to protect \texttt{ACTING} blocks already durable in Tier-2. & Use \texttt{low\_queue} on transient staging gateways and long-horizon eviction (\texttt{auto\_belady}) only on retention tiers. \\
\textbf{2. Native Slab-Elastic Tier-1} & Out-of-tree Tier-2 cut logical SSD reads $83\%$--$85\%$ yet paid $+6.5\%$--$11.3\%$ makespan vs.\ Stock. & Copying $0.2$--$2.8\text{ TiB}$ across Tier-1$\leftrightarrow$Tier-2 DRAM costs more than uncontended local NVMe. & Make \texttt{vLLM}/\texttt{SGLang}'s \emph{primary} CPU KV allocator natively \texttt{mmap}/\texttt{munmap} slab-elastic (zero extra copy). \\
\textbf{3. Domain-Matched Signals} & Raw \texttt{memory.current} held $0.9$--$2.7\text{ GiB}$ ghost cache at $0\text{ MiB}$ live RAM; GPU HBM stayed $99.9\%$ full. & Exited \texttt{inactive\_file} cache fools cgroup reads; adding host DRAM cannot relieve saturated GPU HBM. & Control sandboxes on $M_{\text{eff}}$ (Eq.~\eqref{eq:eff-ram}) + \texttt{memory.reclaim}; drive host elasticity solely from Tier-2 fill/evicts. \\
\textbf{4. Know When Not to Pace} & Static $C=48$ added $17$--$29\text{ s}$ wait; black-box auto-pacing clamped $C_{\text{sat}}=22$ ($47\text{ s}$ wait, $128/192$). & External gates starve native continuous batchers; pre-saturation latency watermarks underestimate GPU batching. & Default unpaced (\texttt{--max-inflight 0}) on native-priority engines; opt into WFQ for $N\ge 256$ or \texttt{--pacing-auto-engage} for non-priority engines. \\
\bottomrule
\end{tabular}
\end{table*}

\paragraph{1. Heterogeneous Cache Tiers Must Not Share One Eviction Policy (\emph{Two-Tier Policy Inversion}).}
Our first \texttt{E1} run stacked \texttt{auto\_belady} on both a $1.5\text{ GiB}$ Tier-1 staging buffer and Tier-2 slabs, causing \texttt{Static 50/50} makespan to explode to $1{,}009.7\text{ s}$ ($98.4\%$ of $142\text{k}$ Tier-1 evictions were active \texttt{THINKING} prefills). Because \texttt{auto\_belady} scores queued prefills as farther-in-future than short tool calls, Tier-1 evicted blocks \emph{staging for GPU prefill} to protect \texttt{ACTING} blocks \emph{already durable in Tier-2}. Specializing Tier-1 to \texttt{low\_queue} ($4\text{ GiB}$) immediately dropped evictions $-67.8\%$ and makespan $-40.6\%$ (Figure~\ref{fig:e1}b; noting Tier-1 size and policy changed together). This principle generalizes to all multi-tier KV stores (\texttt{vLLM}, \texttt{LMCache}~\cite{cheng2025lmcache}, \texttt{Mooncake}~\cite{qin2025mooncake}, \texttt{CachedAttention}~\cite{gao2024cachedattention}).

\paragraph{2. Unified Memory Eliminates PCIe Copies, Not Engine-Internal DRAM Copies.}
Across \texttt{E1} and \texttt{E4a}, \texttt{CoPack} cut logical KV disk reads by $83\%$--$85\%$ yet ran $6.5\%$--$11.3\%$ slower than Stock \texttt{vLLM} because out-of-tree elasticity sits behind a startup-pinned Tier-1 staging buffer, paying a CPU$\leftrightarrow$CPU \texttt{memcpy} on every store and promotion ($2.80\text{ TiB}$ in \texttt{E4a}). \textbf{Recommendation for engine authors (\texttt{vLLM}~\cite{kwon2023vllm}, \texttt{SGLang}~\cite{zheng2024sglang}):} make the \emph{primary Tier-1 CPU KV allocator} natively \texttt{mmap}/\texttt{munmap} slab-elastic to capture both zero-copy speed and cross-boundary elasticity.

\paragraph{3. Control-Plane Signals Must Match the Actuated Resource Domain.}
At run completion with strictly $0\text{ MiB}$ of live sandbox memory, raw \texttt{cgroup v2} \texttt{memory.current} still reported $0.9$--$2.7\text{ GiB}$ of dead clean \texttt{inactive\_file} page cache, while GPU KV occupancy stayed pegged at $99.9\%$--$100\%$ by design. Orchestrators must strip clean cache via Eq.~\eqref{eq:eff-ram} (paired with \texttt{memory.reclaim}~\cite{linux_cgroupv2_psi}), actuate host-DRAM elasticity strictly from Tier-2 fill/eviction signals rather than GPU HBM occupancy, and reserve \texttt{drain\_urgent} solely for physical PSI or OOM emergencies.

\paragraph{4. Know When Not to Pace (Pacing Regimes Across SLOs and Engines).}
Experiment~\texttt{E2} proves concurrency pacing is a potent memory-safety primitive ($0$ spills in \texttt{R4}; $-64.3\%$ \texttt{BATCH} p95 via smooth WFQ in \texttt{R5}), yet \texttt{E6} reveals its real-SLO cost: on engines with native priority queues (\texttt{vLLM}), unpaced Elastic RAM (\texttt{--max-inflight 0}) beats both static gating and black-box auto-pacing on completions, User p95, and \texttt{NORMAL} p95 while matching \texttt{HIGH} protection ($2.16$--$2.63\text{ s}$). Operators should therefore run \textbf{unpaced by default} on native-priority engines under tight SLOs, enable \textbf{static smooth-WFQ pacing} for extreme $N\ge 256$ batch overcommit, and opt into \textbf{engine-agnostic \texttt{--pacing-auto-engage}} on backends without native priority scheduling (\texttt{llama.cpp}, Ollama, MLX) or strict \texttt{HIGH}-isolation deployments.

\section{Threats to Validity and Related Work}
\label{sec:discussion}

\paragraph{Confounders Closed vs.\ Open Limitations.}
Phase~II (\texttt{E6}) directly closed four Phase~I threats: \texttt{fadvise\_dontneed=True} confirmed $-85.1\%$ to $-94.7\%$ unmasked physical NVMe write savings; unified $60\text{ s}$ end-to-end deadlines removed timeout-placement bias; \texttt{Stock + Pacing} and \texttt{CoPack Unpaced} separated elastic RAM from gating; and strict post-final-turn \texttt{VERIFY} eliminated \texttt{E5b}'s accounting artifact. Four limitations remain for follow-up work:
\begin{enumerate}
  \item \textbf{Phase~I Re-Runs Under Strict Containers:} Re-running 32B (\texttt{E4a}) and $N=512$ (\texttt{E5b}) with \texttt{fadvise\_\allowbreak dontneed=True}, container memory caps, and unified deadlines will replace Phase~I's buffered-spill logical bounds with direct physical confirmation at 32B/$N=512$ scale.
  \item \textbf{Single-Seed and Harness Scope:} All runs used deterministic \texttt{seed=42} ($\approx 12\text{ h}$ Spark runtime) without multi-seed confidence intervals; \texttt{E3}'s Wave-2 burst lasted $9\text{ s}$ without a Stock baseline; \texttt{E4b} spliced a post-fix run with an earlier baseline; Lesson~1 varied Tier-1 size and policy together; and our coding harness runs real \texttt{pytest} mutations without executing LLM-generated patches.
  \item \textbf{Throughput-Knee Auto-Pacing:} Replacing pre-saturation latency watermarks with Little's-Law throughput-knee probing ($d(\text{tok/s})/dC$) inside \texttt{--pacing-\allowbreak auto-\allowbreak engage} is an open control-theory direction to avoid under-clamping continuous batchers.
  \item \textbf{Single-Host $\text{TP}=1$ and Engine Scope:} All live results come from one Linux DGX Spark running \texttt{vLLM 0.35.0}; live head-to-head runs against \texttt{LMCache}, \texttt{SGLang HiCache}, \texttt{llama.cpp}, AMD Strix Halo, and Apple Silicon remain future work.
\end{enumerate}

\paragraph{Related Work.}
PagedAttention~\cite{kwon2023vllm}, SGLang RadixAttention~\cite{zheng2024sglang}, CachedAttention~\cite{gao2024cachedattention}, Mooncake~\cite{qin2025mooncake}, LMCache~\cite{cheng2025lmcache}, and \texttt{llama.cpp}~\cite{gerganov2024llamacpp} optimize KV caching assuming a static per-node host memory budget. Firecracker~\cite{agache2020firecracker} and REAP~\cite{ustiugov2021reap} pack serverless sandboxes independently of LLM KV management. Our Paper~1 (\texttt{CoPack-Agents v0.0.1}~\cite{patnala2026copack}) introduced zero-swap sandbox reclamation and phase-aware KV eviction on one host but kept host KV static. \texttt{CoPack v0.0.2} removes that static wall at the physical OS layer via \texttt{mmap}/\texttt{munmap} slabs, shrink-before-grow \texttt{cgroup v2} conservation, tier-specialized eviction, proactive reaping with \texttt{POSIX\_\allowbreak FADV\_\allowbreak DONTNEED} exclusive spill, and selectable admission pacing.

\section{Conclusion}
\label{sec:conclusion}

Static host-RAM splits cannot simultaneously serve dense KV working sets and bursty agent sandboxes on unified-memory workstations. Across six live NVIDIA DGX Spark studies (\texttt{E1}--\texttt{E6}), \texttt{CoPack} (\texttt{v0.0.2}) enforces strict physical memory conservation ($0$ violations across $16$ traces, $0$ OOMs), breathes bidirectionally across $3.0 \leftrightarrow 17.0\text{ GiB}$ in $4.2\text{ s}$, and---in a zero-confounder $60\text{ s}$ real-SLO sweep with \texttt{POSIX\_\allowbreak FADV\_\allowbreak DONTNEED}---doubles closed-wave zero-error density ($32 \to 64$), cuts \texttt{HIGH} p95 $11.2\times$, uniquely meets both $15\text{ s}$ User ($9.61\text{ s}$) and $5\text{ s}$ \texttt{HIGH} ($2.63\text{ s}$) SLOs under overload, and cuts unmasked physical NVMe writes by \textbf{85.1\%--94.7\%}. Equally importantly, our transparent evaluation shows \emph{when not to pace}---defaulting to unpaced Elastic RAM + native priority (\texttt{--max-\allowbreak inflight 0}) while offering engine-agnostic \texttt{--pacing-\allowbreak auto-\allowbreak engage} as an opt-in flag---and motivates natively slab-elastic primary KV allocators in future inference engines. Complete code, unit tests, figure scripts, and raw datasets are available at \url{https://github.com/abhipatnala/copack-agents}.

\bibliographystyle{ACM-Reference-Format}
\bibliography{references}

@misc{patnala2026copack,
  author        = {Patnala, Avinash and Somarouthu, Sai Srinivas and Singh, Reetu},
  title         = {{CoPack-Agents}: Zero-Swap Memory Reclamation and Phase-Aware {KV} Scheduling for Co-Located {AI} Agents},
  year          = {2026},
  eprint        = {2612.35695},
  archivePrefix = {arXiv},
  primaryClass  = {cs.DC}
}

@inproceedings{kwon2023vllm,
  author    = {Kwon, Woosuk and Li, Zhuohan and Zhuang, Siyuan and Sheng, Ying and Zheng, Lianmin and Yu, Cody Hao and Gonzalez, Joseph E. and Zhang, Hao and Stoica, Ion},
  title     = {Efficient Memory Management for Large Language Model Serving with {PagedAttention}},
  booktitle = {29th Symposium on Operating Systems Principles (SOSP '23)},
  year      = {2023},
  pages     = {611--626},
  publisher = {ACM}
}

@inproceedings{zheng2024sglang,
  author    = {Zheng, Lianmin and Yin, Liangsheng and Xie, Zhiqiang and Sun, Chuyue and Huang, Jeff and Yu, Cody Hao and Cao, Shiyi and Kozyrakis, Christos and Stoica, Ion and Gonzalez, Joseph E. and Barrett, Clark and Sheng, Ying},
  title     = {{SGLang}: Efficient Execution of Structured Language Model Programs},
  booktitle = {Advances in Neural Information Processing Systems (NeurIPS '24)},
  year      = {2024}
}

@inproceedings{gao2024cachedattention,
  author    = {Gao, Bin and He, Zhuomin and Sharma, Puru and Kang, Qingxuan and Jevdjic, Djordje and Deng, Junbo and Yang, Xingkun and Yu, Zhou and Zuo, Pengfei},
  title     = {Cost-Efficient Large Language Model Serving for Multi-Turn Conversations with {CachedAttention}},
  booktitle = {USENIX Annual Technical Conference (USENIX ATC '24)},
  year      = {2024},
  pages     = {111--126},
  publisher = {USENIX Association}
}

@inproceedings{qin2025mooncake,
  author    = {Qin, Ruoyu and Li, Zheming and He, Weiran and Zhang, Mingxing and Wu, Yongwei and Zheng, Weimin and Xu, Xinran},
  title     = {{Mooncake}: A {KVCache}-Centric Disaggregated Architecture for {LLM} Serving},
  booktitle = {23rd USENIX Conference on File and Storage Technologies (FAST '25)},
  year      = {2025},
  publisher = {USENIX Association}
}

@misc{cheng2025lmcache,
  author       = {Cheng, Yihua and Liu, Yuhan and Yao, Jiayi and Du, Kuntai and Jiang, Junchen},
  title        = {{LMCache}: An Efficient {KV} Cache Layer for Enterprise-Scale {LLM} Inference},
  year         = {2025},
  howpublished = {arXiv preprint / Open-Source System},
  url          = {https://github.com/LMCache/LMCache}
}

@inproceedings{agache2020firecracker,
  author    = {Agache, Alexandru and Brooker, Marc and Iordache, Alexandra and Liguori, Anthony and Neugebauer, Rolf and Piwonka, Phil and Popa, Diana-Maria},
  title     = {Firecracker: Lightweight Virtualization for Serverless Applications},
  booktitle = {17th USENIX Symposium on Networked Systems Design and Implementation (NSDI '20)},
  year      = {2020},
  pages     = {419--434},
  publisher = {USENIX Association}
}

@inproceedings{ustiugov2021reap,
  author    = {Ustiugov, Dmitrii and Petrov, Plamen and Kogias, Marios and Bugnion, Edouard and Grot, Boris},
  title     = {Benchmarking, Analysis, and Optimization of Serverless Function Snapshots},
  booktitle = {26th ACM International Conference on Architectural Support for Programming Languages and Operating Systems (ASPLOS '21)},
  year      = {2021},
  pages     = {559--572},
  publisher = {ACM}
}

@article{belady1966min,
  author  = {B{\'e}l{\'a}dy, L{\'a}szl{\'o} A.},
  title   = {A Study of Replacement Algorithms for a Virtual-Storage Computer},
  journal = {IBM Systems Journal},
  volume  = {5},
  number  = {2},
  pages   = {78--101},
  year    = {1966}
}

@inproceedings{demers1989wfq,
  author    = {Demers, Alan and Keshav, Srinivasan and Shenker, Scott},
  title     = {Analysis and Simulation of a Fair Queueing Algorithm},
  booktitle = {ACM SIGCOMM Symposium on Communications Architectures and Protocols},
  year      = {1989},
  pages     = {1--12},
  publisher = {ACM}
}

@article{parekh1993gps,
  author  = {Parekh, Abhay K. and Gallager, Robert G.},
  title   = {A Generalized Processor Sharing Approach to Flow Control in Integrated Services Networks: The Single-Node Case},
  journal = {IEEE/ACM Transactions on Networking},
  volume  = {1},
  number  = {3},
  pages   = {344--357},
  year    = {1993}
}

@article{brakmo1995vegas,
  author  = {Brakmo, Lawrence S. and Peterson, Larry L.},
  title   = {{TCP} {Vegas}: End to End Congestion Avoidance on a Global Internet},
  journal = {IEEE Journal on Selected Areas in Communications},
  volume  = {13},
  number  = {8},
  pages   = {1465--1480},
  year    = {1995}
}

@misc{hui2024qwen25coder,
  author        = {Hui, Binyuan and Yang, Jian and Cui, Zeyu and Yang, Jiaxi and Liu, Dayiheng and Zhang, Lei and Liu, Tianyu and Zhang, Jiajun and Yu, Bowen and Dang, Kai and others},
  title         = {{Qwen2.5-Coder} Technical Report},
  year          = {2024},
  eprint        = {2409.12186},
  archivePrefix = {arXiv},
  primaryClass  = {cs.CL}
}

@misc{qwen2024qwen25,
  author        = {{Qwen Team}},
  title         = {{Qwen2.5} Technical Report},
  year          = {2024},
  eprint        = {2412.15115},
  archivePrefix = {arXiv},
  primaryClass  = {cs.CL}
}

@misc{bai2025qwen25vl,
  author        = {Bai, Shuai and Chen, Keqin and Liu, Xuejing and Wang, Jialin and Ge, Wenbin and Song, Sibo and Dang, Kai and Wang, Peng and Wang, Shijie and Tang, Jun and others},
  title         = {{Qwen2.5-VL} Technical Report},
  year          = {2025},
  eprint        = {2502.13923},
  archivePrefix = {arXiv},
  primaryClass  = {cs.CV}
}

@misc{linux_cgroupv2_psi,
  author       = {Heo, Tejun and Weiner, Johannes},
  title        = {Control Group v2 and Pressure Stall Information ({PSI})},
  howpublished = {Linux Kernel Documentation},
  year         = {2024},
  url          = {https://docs.kernel.org/admin-guide/cgroup-v2.html}
}

@misc{gerganov2024llamacpp,
  author       = {Gerganov, Georgi and {llama.cpp Contributors}},
  title        = {{llama.cpp}: {LLM} Inference in {C/C++}},
  howpublished = {Open-Source Software},
  year         = {2024},
  url          = {https://github.com/ggml-org/llama.cpp}
}

\end{document}